\documentclass[aps,prb,twocolumn,superscriptaddress,floatfix]{revtex4-2}

\usepackage{graphicx}

\usepackage{bm}%
\usepackage{xcolor}
\colorlet{RED}{red}%
\usepackage{url}
\usepackage{bookmark}
\usepackage{amsmath}
\usepackage{tikz}

\newcommand{\be}{\begin{equation}}
\newcommand{\ee}{\end{equation}}

\def\bea{\begin{eqnarray}}
\def\eea{\end{eqnarray}}

\newcommand{\Vperp}{V_{\perp}}
\newcommand{\dop}{\delta}
\newcommand{\Jpar}{J_{\parallel}}
\newcommand{\Jperp}{J_{\perp}}
\newcommand{\qvec}{\mathbf{q}}
\newcommand{\kvec}{\mathbf{k}}
\newcommand{\qc}{\mathbf{q}_{c}}
\newcommand{\zBOP}{z\text{-BOP}}

\def\ii{\mathrm{i}}

\newcommand{\lameff}{\lambda^{\mathrm{eff}}}
\newcommand{\GamT}{\widetilde{\Gamma}}

\usetikzlibrary{arrows.meta,decorations.pathmorphing,decorations.markings,positioning}

\tikzset{
  fermion/.style={thick,postaction={decorate},
    decoration={markings,mark=at position 0.58 with {\arrow{Stealth[length=2.2mm]}}}},
  fline/.style={thick},
  boson/.style={thick,decorate,decoration={snake,amplitude=0.7mm,segment length=2.31mm}},
  bosontop/.style={thick,decorate,decoration={snake,amplitude=0.7mm,segment length=2.31mm,post length=1.48mm}},
  bosonhead/.style={postaction={decorate},
    decoration={markings,mark=at position 1 with {\arrow{Stealth[length=2.2mm]}}}},
  vtx/.style={circle,fill=black,inner sep=1.3pt}
}

\begin{document}

\title{Screening of the Out-of-Plane Coulomb Repulsion by Strong Correlations and Robustness of Superconductivity in Bilayer Nickelates}

\author{Luciano Zinni}
\affiliation{Facultad de Ciencias Exactas, Ingenier\'{\i}a y Agrimensura (UNR-CONICET), Avenida Pellegrini 250, 2000 Rosario, Argentina}

\author{Jun Zhan}
\affiliation{Department of Physics, Nagoya University, Nagoya 464-8602, Japan}

\author{Mat\'{\i}as Bejas}
\affiliation{Facultad de Ciencias Exactas, Ingenier\'{\i}a y Agrimensura and Instituto de F\'{\i}sica Rosario (UNR-CONICET), Avenida Pellegrini 250, 2000 Rosario, Argentina}

\author{Xianxin Wu}
\affiliation{Institute of Theoretical Physics, Chinese Academy of Sciences, Beijing, China}

\author{Andreas P. Schnyder}
\affiliation{Max Planck Institute for Solid State Research, Heisenbergstrasse 1, 70569 Stuttgart, Germany}

\author{Andr\'es Greco}
\email{agreco@fceia.unr.edu.ar}
\affiliation{Facultad de Ciencias Exactas, Ingenier\'{\i}a y Agrimensura and Instituto de F\'{\i}sica Rosario (UNR-CONICET), Avenida Pellegrini 250, 2000 Rosario, Argentina}

\date{\today}

\begin{abstract}
In bilayer nickelates, the relevance of electronic correlations is widely accepted. The basic building block of these materials is the bilayer unit, and the out-of-plane spin exchange $J_\perp$ is expected to play an important role in the pairing. However, the inevitable out-of-plane Coulomb repulsion
$V_\perp$ --- which acts along the same bonds as $J_\perp$ and directly opposes this
pairing --- has received much less attention. Here, we address how strong
correlations influence $J_\perp$-driven superconductivity in the presence of
$V_\perp$. To this end, we study the minimal bilayer $t$-$J_\perp$-$V_\perp$
model in a large-$N$ expansion, which implements the local no-double-occupancy
constraint and systematically includes fluctuations beyond mean field. At the
mean-field level, the $s_\pm$ superconductivity induced by $J_\perp$ is
destroyed already at $V_\perp=J_\perp$. Beyond mean field, the fluctuations
enforcing the local constraint strongly screen $V_\perp$ in the pairing channel and make superconductivity
robust, so that at quarter-filling, the case relevant for bilayer nickelates, it survives up to
$V_\perp\simeq 5J_\perp$. This screening persists over a broad doping range. Other pairing symmetries, $s_{++}$ and $d_{x^2-y^2}$, become leading
only close to the charge instability driven by $V_\perp$. Our results indicate
that strong correlations protect $s_\pm$ superconductivity against the
out-of-plane Coulomb repulsion, and give support to multiorbital descriptions of
bilayer nickelates that neglect $V_\perp$, including those formulated within a weak-coupling scheme.
\end{abstract}

\maketitle

\section{Introduction}

The discovery of superconductivity in pressurized~\cite{sun23,hou23} and ambient-pressure thin-film~\cite{ko25,zhou25} bilayer nickelates has opened one of the most dynamic areas of research in condensed matter physics.
The presence of $d$ orbitals from the Ni atoms and the high value of the superconducting critical temperature $T_c$ of about $80$~K~\cite{sun23,hou23}, or even higher~\cite{fli26,qiu2025}, provide evidence for the relevance of strong electronic correlations, as in the high-$T_c$ cuprates~\cite{keimer15}.
The two families, however, differ in two key respects. While cuprates feature single-layer basic units with a single active $d_{x^2-y^2}$ orbital, nickelates consist of bilayer basic units involving two active orbitals, $d_{z^2}$ and $d_{x^2-y^2}$. Because of this bilayer structure, out-of-plane interactions are expected to play a key role, particularly the out-of-plane spin exchange $\Jperp$ between $d_{z^2}$ orbitals.
To describe nickelates, a wide range of theoretical models --- spanning from multiorbital frameworks ($d_{z^2}$ and $d_{x^2-y^2}$) to effective one-orbital descriptions ($d_{x^2-y^2}$) --- and various analytical approximations have been proposed (see Refs.~\cite{Qiu_2026,zhang2026,wang2024normal,zhang2026exp,wang_2025Re,jianjian26} for recent and comprehensive reviews).
Bilayer $t$-$J$-type models provide a natural framework to incorporate strong electronic correlations~\cite{oh2025dop,pan2026review}. Of particular relevance to the present work is the minimal one-orbital ($d_{x^2-y^2}$) bilayer $t$-$\Jpar$-$\Jperp$ model, in which strong correlations combined with Hund's coupling $J_H$ effectively transfer the out-of-plane spin exchange $\Jperp$ from the $d_{z^2}$ to the $d_{x^2-y^2}$ orbitals~\cite{lu24,qu24}. For the undoped parent compound La$_3$Ni$_2$O$_7$, the $d_{x^2-y^2}$ orbital is expected to be at quarter-filling.

While most nickelate research focuses on the fundamental role of $\Jperp$, the inevitable out-of-plane Coulomb repulsion $\Vperp$ remains less explored, but interest in it is growing (see Refs.~\cite{oh2025,oh2025dop,pan2026review,lange2024,yang23t,borchia2025} for $t$-$J$-type studies and Refs.~\cite{xi2025,zhan2025i,braz2025} for multiorbital models). At the mean-field level in bilayer $t$-$J$-type models, $\Vperp$ weakens or suppresses superconductivity. The same occurs in weak-coupling treatments of multiorbital models, where $\Vperp$ was shown to suppress $s_\pm$ pairing while driving a transition toward a $d_{x^2-y^2}$~\cite{zhan2025i,xi2025} or $d_{xy}$~\cite{braz2025} pairing state.

In bilayer nickelates, $\Vperp$ is more than just an additional parameter of the model, since its strength can increase under pressure, as established for organic conductors such as $\theta\text{-(BETS)}_2\text{Ag(CN)}_2$, $\theta\text{-(BETS)}_4\text{Cu}_2\text{Cl}_6$, and $\theta\text{-(BO)}_2\text{Cl(H}_2\text{O)}_3$~\cite{merino01}, as well as $\alpha\text{-(BEDT-TTF)}_2M\text{Hg(SCN)}_4$ under chemical pressure~\cite{merino06}.

In the present paper, we study the role of $\Vperp$ in the minimal bilayer $t$-$\Jperp$-$\Vperp$ model in strong coupling, using a large-$N$ expansion. By treating fluctuations beyond mean-field theory, we find that those associated with the local no-double-occupancy constraint strongly screen $\Vperp$. Consequently, the $s_{\pm}$ superconductivity induced by $\Jperp$ --- which at the mean-field level is destroyed by a repulsion as small as $\Vperp = \Jperp$ --- remains robust up to $\Vperp \simeq 5\Jperp$ at quarter-filling. Although our calculation is performed within the minimal $t$-$\Jperp$-$\Vperp$ model, we expect our findings to extend beyond this simplified framework. In particular, our results provide theoretical support for multiorbital calculations, suggesting that once strong correlation effects are properly accounted for, $\Vperp$ is effectively screened, thereby reinforcing the robustness of $s_\pm$ superconductivity and even validating models that omit $\Vperp$.

The paper is organized as follows. In Sec.~\ref{sec:model} we present the model, the large-$N$ formalism, and the pairing interaction. In Sec.~\ref{sec:main} we discuss the pairing at the mean-field level (Sec.~\ref{sec:MF}) and beyond mean field (Sec.~\ref{sec:spm}). The conclusions are presented in Sec.~\ref{sec:conclusions}. The robustness of our results against the in-plane exchange $\Jpar$ is discussed in the Appendix.

\section{Theoretical basis}
\label{sec:model}

\subsection{The model and formalism}

Focusing here on the key and novel features that distinguish bilayer nickelates, and without loss of generality, we study the minimal bilayer $t$-$\Jperp$-$\Vperp$ model,
\begin{align}
H ={}& \sum_{i,j,\sigma,\alpha} t_{ij}\,
\tilde{c}^{\dagger}_{i\sigma,\alpha}\tilde{c}_{j\sigma,\alpha}
+ t_{\perp}\sum_{i,\sigma,\alpha}
\tilde{c}^{\dagger}_{i\sigma,\alpha}\tilde{c}_{i\sigma,\bar{\alpha}} \nonumber\\
&+\frac{\Jperp}{2}\sum_{i,\alpha}
\Big(\vec{S}_{i,\alpha}\cdot\vec{S}_{i,\bar{\alpha}}
-\tfrac{1}{4}n_{i,\alpha}n_{i,\bar{\alpha}}\Big) \nonumber\\
&+ \Vperp\sum_{i} n_{i,1}n_{i,2}
-\mu\sum_{i,\alpha} n_{i,\alpha}\,,
\label{eq:H}
\end{align}
where $\alpha=1,2$ labels the planes and $\bar\alpha$ is the opposite plane.
The hopping $t_{ij}$ takes the values $t$ and $t'$ between first and second
neighbors in each plane, $t_\perp$ and $\Jperp$ are the out-of-plane hopping and out-of-plane spin exchange, respectively, $\Vperp$ is the out-of-plane
Coulomb repulsion, and $\mu$ is the chemical potential.
$\tilde{c}^{\dagger}_{i\sigma,\alpha}$ ($\tilde{c}_{i\sigma,\alpha}$) are the creation (annihilation) operators of electrons at site $i$ of plane $\alpha$ with spin $\sigma (=\uparrow, \downarrow)$  in the Fock space without double occupancy at any site, which accounts for the strong correlation effects. That is, the operators $\tilde{c}$ are Hubbard operators~\cite{hubbard63} and not usual fermions. $n_{i,\alpha}=\sum_{\sigma} \tilde{c}^{\dagger}_{i\sigma,\alpha}\tilde{c}_{i\sigma,\alpha}$ is the electron density operator, and $\vec{S}_{i,\alpha}$ is the spin operator.

Since the bilayer is the basic unit of these materials, we focus on the out-of-plane spin exchange $\Jperp$ and do not consider the in-plane exchange $\Jpar$. In Ref.~\cite{zinni26} it was shown that the out-of-plane physics generated by $\Jperp$ is robust against the inclusion of a realistic $\Jpar$, and in the Appendix we show that the same holds for the screening of $\Vperp$ discussed here.

It is highly nontrivial to analyze the strong correlation effects systematically in the context of $t$-$J$-type models. Here we employ a large-$N$ technique formulated in a path-integral representation for Hubbard operators in Refs.~\cite{foussats04,bejas12,yamase21}.  In the large-$N$ scheme, the number of spin components is extended from 2 to $N$ and physical quantities are computed by counting the powers of $1/N$ systematically. Although the large-$N$ approximation favors charge fluctuations over spin fluctuations, the advantage of this method is that it treats all possible charge excitations on an equal footing~\cite{bejas12,bejas14},  and it is most reliable at high and intermediate doping, as is the case in bilayer nickelates, where the $d_{x^2-y^2}$ orbitals are at quarter-filling.

At leading order in $1/N$ the system is in the correlated homogeneous paramagnetic (CHP) state, whose quasiparticles form bonding and antibonding bands (for a complete and detailed description of the formalism see Refs.~\cite{zinni26,bejas25})
\begin{equation}
\begin{aligned}
\varepsilon^{\pm}_{\kvec} &= \varepsilon^{\parallel}_{\kvec}\pm\varepsilon_{\perp},\\
\varepsilon^{\parallel}_{\kvec} &= -2t\frac{\dop}{2}\bigl(\cos k_x+\cos k_y\bigr)
-4t'\frac{\dop}{2}\cos k_x\cos k_y-\mu,\\
\varepsilon_{\perp} &= t_{\perp}\frac{\dop}{2}-\chi',
\end{aligned}
\label{eq:bands}
\end{equation}
where $\chi'$ is the static value of the out-of-plane bond field generated by $\Jperp$.
For a given hole doping $\dop$, measured from half-filling, $\mu$ and $\chi'$ are determined self-consistently from
\begin{align}
1-\dop &= \frac{1}{N_s}\sum_{\kvec}
\bigl[n_F(\varepsilon^{+}_{\kvec})+n_F(\varepsilon^{-}_{\kvec})\bigr],
\label{eq:mu}\\
\chi' &= \frac{\Jperp}{4N_s}\sum_{\kvec}
\bigl[n_F(\varepsilon^{+}_{\kvec})-n_F(\varepsilon^{-}_{\kvec})\bigr],
\label{eq:chip}
\end{align}
where $n_F$ is the Fermi function and $N_s$ is the number of sites in each plane.

The fluctuating fields are collected in the six-component bosonic field
\begin{equation}
\delta X^{a}=\bigl(\delta R_{i,1},\delta\lambda_{i,1},\delta R_{i,2},\delta\lambda_{i,2},
r_{\perp,i},A_{\perp,i}\bigr),
\label{eq:dX}
\end{equation}
with $a=1,\dots,6$. Here, $\delta R_{i,\alpha}$ and $\delta\lambda_{i,\alpha}$, at site $i$ of plane $\alpha$, are the charge fluctuation and the fluctuation of the Lagrange multiplier that enforces
the no-double-occupancy constraint, respectively. The fields $r_{\perp,i}$ and $A_{\perp,i}$ are the real and
imaginary fluctuations of the out-of-plane bond field,
$\Delta'_{i}=\chi'\bigl(1+r_{\perp,i}+\ii A_{\perp,i}\bigr)$~\cite{zinni26}. The dressed
bosonic propagator is obtained from the Dyson equation
\begin{equation}
D^{-1}_{ab}(\qvec,\ii\omega_n)=\bigl[D^{(0)}_{ab}(\qvec,\ii\omega_n)\bigr]^{-1}
-\Pi_{ab}(\qvec,\ii\omega_n),
\label{eq:Dyson}
\end{equation}
where $\qvec$ and $\omega_n$ are the momentum and the bosonic Matsubara frequency, respectively, and $D^{(0)}_{ab}$ is the bare propagator, which represents the mean-field
level. In the basis of Eq.~(\ref{eq:dX}), its inverse reads
\begin{align}
&\bigl[D^{(0)}_{ab}(\qvec,\ii\omega_n)\bigr]^{-1}=\nonumber\\
&N\setlength{\arraycolsep}{2pt}
\begin{pmatrix}
0 & \tfrac{\dop}{2} & \tfrac{\dop^{2}}{2}\bigl[\tfrac{\Vperp}{2}-\tfrac{\Jperp}{4}\bigr] & 0 & 0 & 0\\[5pt]
\tfrac{\dop}{2} & 0 & 0 & 0 & 0 & 0\\[5pt]
\tfrac{\dop^{2}}{2}\bigl[\tfrac{\Vperp}{2}-\tfrac{\Jperp}{4}\bigr] & 0 & 0 & \tfrac{\dop}{2} & 0 & 0\\[5pt]
0 & 0 & \tfrac{\dop}{2} & 0 & 0 & 0\\[5pt]
0 & 0 & 0 & 0 & \tfrac{4\chi'^{2}}{\Jperp} & 0\\[5pt]
0 & 0 & 0 & 0 & 0 & \tfrac{4\chi'^{2}}{\Jperp}
\end{pmatrix}.
\label{eq:D0}
\end{align}
It is real, symmetric, and momentum independent, and it has two sectors: the
charge-constraint sector, $a,b=1,\dots,4$, and the $z$-bond sector, $a,b=5,6$.
Note that $\Jperp$ enters both sectors. It appears in the charge-constraint
sector, through the $\delta R_1$-$\delta R_2$ entry between the planes, and in the
$z$-bond sector, through $4\chi'^2/\Jperp$. The Coulomb repulsion instead enters
only in the charge-constraint sector, and always in the combination
$(\Vperp/2-\Jperp/4)$. The bosonic self-energy $\Pi_{ab}$ is given in
Refs.~\cite{bejas25,zinni26}.

\begin{figure}[t]
\centering
\begin{tikzpicture}
\begin{scope}[shift={(0,0)}]
  \draw[fermion] (-1.3,0) -- (0,0);
  \draw[fermion] (0,0) -- (1.3,0);
  \draw[bosontop] (0,0) -- (0,-0.843);
  \draw[boson] (0,-0.843) -- (0,-1.538);
  \path[bosonhead] (0,-0.4) -- (0,-0.843);
  \node[vtx] at (0,0) {};
  \node[above left] at (-0.12,0.02) {$\alpha,\ \kvec\!\uparrow$};
  \node[above right] at (0.12,0.02) {$\beta,\ \kvec'\!\uparrow$};
  \node[right] at (0.14,-0.76) {$a,\ \qvec$};
  \node at (0,-1.88) {$\Lambda_{\alpha\beta,a}$};
  \node at (-1.3,0.65) {(a)};
\end{scope}
\begin{scope}[shift={(4.2,0)}]
  \draw[fermion] (-1.3,0) -- (0,0);    \draw[fermion] (0,0) -- (1.3,0);
  \draw[fermion] (-1.3,-1.538) -- (0,-1.538);  \draw[fermion] (0,-1.538) -- (1.3,-1.538);
  \draw[bosontop] (0,0) -- (0,-0.843);
  \draw[boson] (0,-0.843) -- (0,-1.538);
  \path[bosonhead] (0,-0.4) -- (0,-0.843);
  \node[vtx] at (0,0) {}; \node[vtx] at (0,-1.538) {};
  \node[above left] at (-0.12,0.02) {$\alpha,\ \kvec\!\uparrow$};
  \node[above right] at (0.12,0.02) {$\beta,\ \kvec'\!\uparrow$};
  \node[below left] at (-0.12,-1.558) {$\gamma,\ -\kvec\!\downarrow$};
  \node[below right] at (0.12,-1.558) {$\rho,\ -\kvec'\!\downarrow$};
  \node at (-0.25,-0.3) {\small $a$};
  \node at (-0.25,-1.24) {\small $b$};
  \node[right] at (0.14,-0.76) {$\qvec=\kvec-\kvec'$};
  \node at (0,-2.49) {$g_{\alpha\beta,\gamma\rho}=\sum_{ab}\Lambda_{\alpha\beta,a}\,D_{ab}\,\Lambda_{\gamma\rho,b}$};
  \node at (-1.3,0.65) {(b)};
\end{scope}
\begin{scope}[shift={(2.1,-3.5)}]
  \draw[fermion] (-1.3,0) -- (0,0);    \draw[fermion] (0,0) -- (1.3,0);
  \draw[fermion] (-1.3,-1.538) -- (0,-1.538);  \draw[fermion] (0,-1.538) -- (1.3,-1.538);
  \draw[bosontop] (0,0) -- (0,-0.843);
  \draw[boson] (0,-0.843) -- (0,-1.538);
  \path[bosonhead] (0,-0.4) -- (0,-0.843);
  \node[vtx] at (0,0) {}; \node[vtx] at (0,-1.538) {};
  \node[above left] at (-0.12,0.02) {$\nu,\ \kvec\!\uparrow$};
  \node[above right] at (0.12,0.02) {$\nu',\ \kvec'\!\uparrow$};
  \node[below left] at (-0.12,-1.558) {$\tau,\ -\kvec\!\downarrow$};
  \node[below right] at (0.12,-1.558) {$\tau',\ -\kvec'\!\downarrow$};
  \node[right] at (0.14,-0.76) {$\qvec=\kvec-\kvec'$};
  \node at (0,-2.49) {$\Gamma_{\nu\nu',\tau\tau'}=\sum_{\alpha\beta\gamma\rho} U_{\alpha\nu}U_{\beta\nu'}U_{\gamma\tau}U_{\rho\tau'}\,g_{\alpha\beta,\gamma\rho}$};
  \node at (-1.3,0.65) {(c)};
\end{scope}
\end{tikzpicture}
\caption{(a) Three-leg vertex $\Lambda_{\alpha\beta,a}$, which transports a fermion from
plane $\alpha$ to plane $\beta$ through its interaction with the boson $\delta X^{a}$
(wavy line). (b) Pairing interaction in the plane basis, Eq.~(\ref{eq:g}). (c) The same diagram in the band basis, Eq.~(\ref{eq:Gamma}).}
\label{fig:diagrams}
\end{figure}
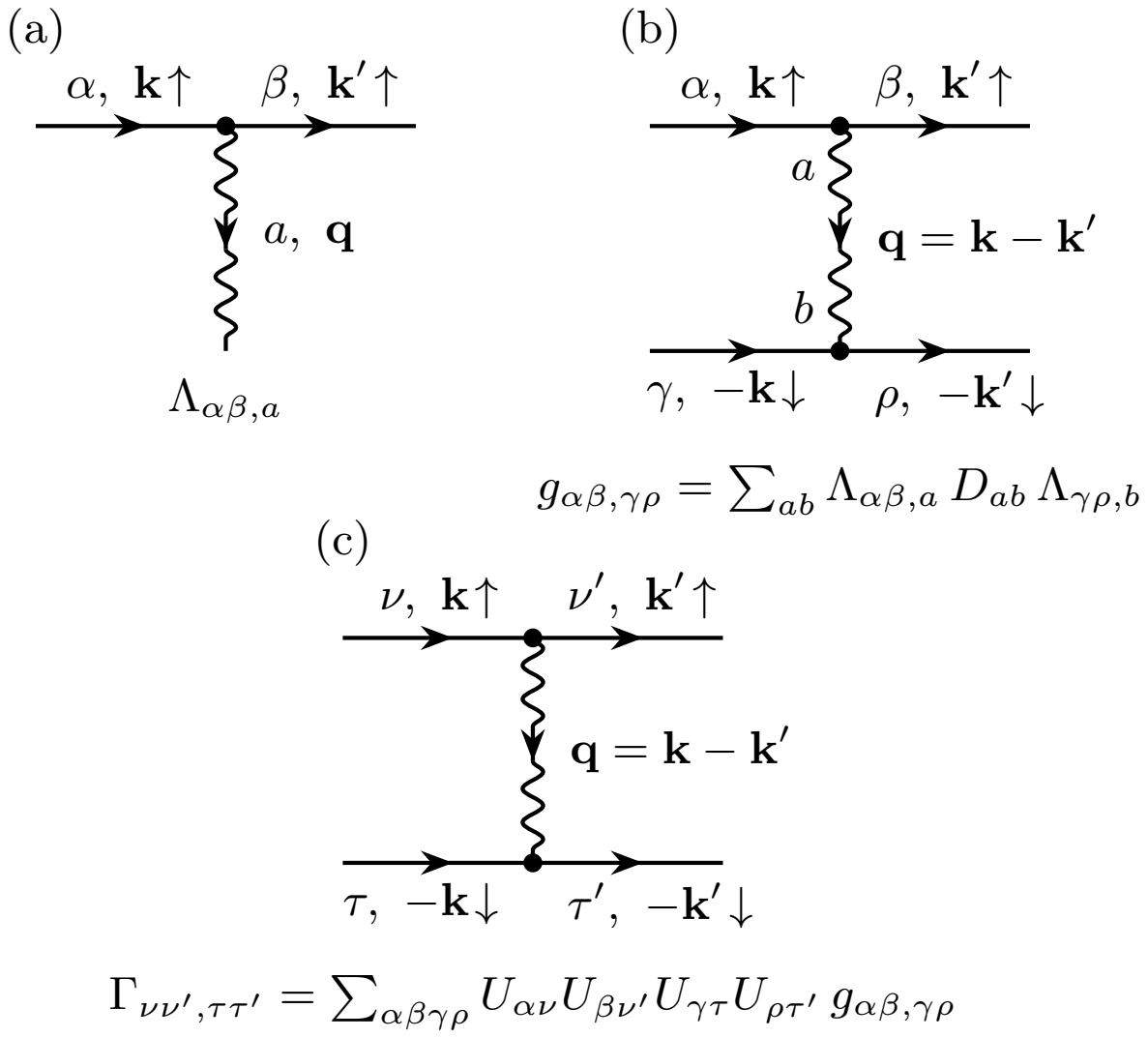

\subsection{Pairing interaction in the plane basis}

Fermions and bosons interact through the three-leg vertex
$\Lambda_{\alpha\beta,a}$ of Fig.~\ref{fig:diagrams}(a), which scatters a
fermion from plane $\alpha$ to plane $\beta$ with the boson $\delta X^{a}$
attached. The effective interaction in the singlet pairing channel,
Fig.~\ref{fig:diagrams}(b), is
\begin{equation}
g_{\alpha\beta,\gamma\rho}(\qvec,\ii\omega_n)=\sum_{ab}
\Lambda_{\alpha\beta,a}\,D_{ab}(\qvec,\ii\omega_n)\,\Lambda_{\gamma\rho,b},
\label{eq:g}
\end{equation}
 with $\qvec=\kvec-\kvec'$, where $\alpha,\beta,\gamma,\rho=1,2$ are plane indices.

In the following we treat the pairing in the weak-coupling limit, i.e., we work at $\ii\omega_n=0$ with both fermions on the Fermi surface (FS), and we omit the frequency argument. In this limit the vertices are constants, and in the basis of Eq.~(\ref{eq:dX}) they read~\cite{zinni26}
{\postdisplaypenalty=10000
\begin{equation}
\begin{aligned}
\Lambda_{11,a}&=\bigl(-\mu,\,-1,\,0,\,0,\,0,\,0\bigr),\\
\Lambda_{22,a}&=\bigl(0,\,0,\,-\mu,\,-1,\,0,\,0\bigr),\\
\Lambda_{12,a}&=\chi'\bigl(-\tfrac{1}{2},\,0,\,-\tfrac{1}{2},\,0,\,1,\,\ii\bigr),\\
\Lambda_{21,a}&=\chi'\bigl(-\tfrac{1}{2},\,0,\,-\tfrac{1}{2},\,0,\,1,\,-\ii\bigr).
\end{aligned}
\label{eq:vertices}
\end{equation}}%
The component associated with $A_{\perp}$ is the only one that reverses its sign when the planes are interchanged.

\subsection{Pairing in the band basis}
\label{sec:bands}

To write the pairing problem in the band basis we rotate from the plane basis with the matrix
\begin{equation}
U=\frac{1}{\sqrt2}\begin{pmatrix} 1 & 1\\ 1 & -1\end{pmatrix},
\label{eq:U}
\end{equation}
where the symmetric combination corresponds to $\varepsilon^{+}_{\kvec}$ and the
antisymmetric one to $\varepsilon^{-}_{\kvec}$. Each band $\nu=\pm$ has its own FS sheet,
defined by $\varepsilon^{\nu}_{\kvec_F^{\nu}}=0$, where $\kvec_F^{\nu}$ denotes the Fermi momenta on that sheet. The interaction in the band
basis, Fig.~\ref{fig:diagrams}(c), is
\begin{equation}
\Gamma_{\nu\nu',\tau\tau'}(\qvec)=\sum_{\alpha\beta\gamma\rho}
U_{\alpha\nu}U_{\beta\nu'}U_{\gamma\tau}U_{\rho\tau'}\,
g_{\alpha\beta,\gamma\rho}(\qvec).
\label{eq:Gamma}
\end{equation}
Since all the vertices $\Lambda_{\alpha\beta,a}$ are constants, the momentum dependence of the pairing
interaction comes from $D_{ab}(\qvec)$.
At the Fermi level the two members of a pair must be on
the same FS sheet, so $\nu=\tau$ and $\nu'=\tau'$, and we are left with
\begin{equation}
\begin{aligned}
\GamT_{\nu\nu'}(\kvec-\kvec') &\equiv \Gamma_{\nu\nu',\nu\nu'}(\kvec-\kvec')\\
&= \sum_{ab}\widetilde{\Lambda}_{\nu\nu',a}\,D_{ab}(\kvec-\kvec')\,
\widetilde{\Lambda}_{\nu\nu',b},\\
\widetilde{\Lambda}_{\nu\nu',a} &= \sum_{\alpha\beta}U_{\alpha\nu}U_{\beta\nu'}
\Lambda_{\alpha\beta,a}.
\end{aligned}
\label{eq:GamT}
\end{equation}
That is, the rotation acts on the vertices, while $D_{ab}$ keeps its full
$6\times6$ form. The indices $\nu$ and $\nu'$ are the FS sheets of the incoming
and of the outgoing pair; they need not coincide, since the interaction can
scatter a pair from one FS sheet to the other. This is what makes the pairing
problem a $2\times2$ one, i.e., there are both intra-FS and inter-FS interactions.

\subsection{The pairing matrix}
\label{sec:lambda}

For a gap symmetry with form factor $\eta(\kvec)$ we compute the $2\times2$ matrix
\begin{widetext}
\begin{equation}
\lambda^{\nu\nu'}=\frac{1}{(2\pi)^2}\;
\frac{\displaystyle
\oint_{\mathrm{FS}_{\nu}}\frac{dk_F^{\nu}}{|\nabla\varepsilon^{\nu}_{\kvec_F^{\nu}}|}
\oint_{\mathrm{FS}_{\nu'}}\frac{dk_F^{\nu'}}{|\nabla\varepsilon^{\nu'}_{\kvec_F^{\nu'}}|}\;
\GamT_{\nu\nu'}\bigl(\kvec_F^{\nu}-\kvec_F^{\nu'}\bigr)\,
\eta(\kvec_F^{\nu})\,\eta(\kvec_F^{\nu'})}
{\sqrt{\Bigl[\displaystyle\oint_{\mathrm{FS}_{\nu}}
\frac{dk_F^{\nu}}{|\nabla\varepsilon^{\nu}_{\kvec_F^{\nu}}|}\,\eta^{2}(\kvec_F^{\nu})\Bigr]
\Bigl[\displaystyle\oint_{\mathrm{FS}_{\nu'}}
\frac{dk_F^{\nu'}}{|\nabla\varepsilon^{\nu'}_{\kvec_F^{\nu'}}|}\,\eta^{2}(\kvec_F^{\nu'})\Bigr]}}\;,
\label{eq:lambda}
\end{equation}
\end{widetext}
which is the bilayer version of Eq.~(6) of Ref.~\cite{greco18}. Here $dk_F^{\nu}$ is the line element along the FS sheet $\nu$, and $|\nabla\varepsilon^{\nu}_{\kvec_F^{\nu}}|$ is the Fermi velocity. For the $s$-wave symmetry, $\eta(\kvec)=1$, we denote this matrix by
$\lambda_{s}$ and its elements by $\lambda^{\nu\nu'}_{s}$. For the
$d_{x^2-y^2}$ symmetry, $\eta(\kvec)=\frac{1}{2}(\cos k_x-\cos k_y)$.

The matrix elements $\lambda^{\nu\nu'}_{s}$ by themselves do not determine whether
the channel is attractive. The pairing strength is the largest eigenvalue of the matrix,
$\lameff_{s}$. With the sign convention of Eq.~(\ref{eq:lambda}), a positive
$\lameff_{s}$ means an attractive channel, and therefore a tendency to superconductivity,
while a negative one means a repulsive channel, with no superconductivity.
Note that the matrix elements can all be negative and still give a positive
eigenvalue, as happens in our case (Sec.~\ref{sec:spm}). The eigenvector
determines whether the gap has the same sign on the two FS sheets ($s_{++}$) or
opposite signs ($s_{\pm}$).

\section{Results and discussion}
\label{sec:main}

We use $t'=-0.15t$, $t_{\perp}=0.05t$, $\Jperp=0.8t$, and temperature $T=0$. The chosen values for $t'$ and $t_\perp$ are justified by density functional theory (DFT) calculations~\cite{luo23,gu2026E}. Throughout we compare the mean-field calculation,
where $D_{ab}=D^{(0)}_{ab}$ (i.e., $\Pi_{ab}=0$), and calculations beyond mean
field, where $D_{ab}$ is given by Eq.~(\ref{eq:Dyson}), which includes
$\Pi_{ab}$. All results are for the physical case $N=2$. Energies are given in units of $t$.

\subsection{Mean-field result: $\Vperp=\Jperp$ kills the pairing}
\label{sec:MF}

At the mean-field level, i.e., using $D^{(0)}_{ab}$ in Eq.~(\ref{eq:GamT}), the pairing interaction can be computed analytically. Since $D^{(0)}_{ab}$ is momentum independent, $\GamT_{\nu\nu'}$ is a constant $2\times2$ matrix in the band indices. Focusing first on the contributions that contain $\Jperp$ and $\Vperp$, from Eqs.~(\ref{eq:D0}) and (\ref{eq:vertices}) we obtain
\begin{equation}
\GamT_{\nu\nu'}=
\begin{pmatrix}
\dfrac{\Jperp-\Vperp}{4} & -\dfrac{\Jperp-\Vperp}{4}\\[10pt]
-\dfrac{\Jperp-\Vperp}{4} & \dfrac{\Jperp-\Vperp}{4}
\end{pmatrix},
\label{eq:GamMF}
\end{equation}
where the first row and column correspond to $\nu=+$. Each element contains the contribution $\pm\Jperp/8$ of the $z$-bond sector and the contribution $\pm(\Jperp/8-\Vperp/4)$ of the charge-constraint sector.

For the $s$-wave symmetry Eq.~(\ref{eq:lambda}) gives $\lambda^{\nu\nu'}_{s}=\GamT_{\nu\nu'}\sqrt{N_{\nu}N_{\nu'}}$, where
\begin{equation}
N_{\nu}=\frac{1}{(2\pi)^2}\oint_{\mathrm{FS}_{\nu}}\frac{dk_F^{\nu}}{|\nabla\varepsilon^{\nu}_{\kvec_F^{\nu}}|}
\label{eq:dos}
\end{equation}
is the density of states of the FS sheet $\nu$ at the Fermi level. The pairing matrix then reads
\begin{equation}
\lambda_{s}=\frac{\Jperp-\Vperp}{4}
\begin{pmatrix}
N_{+} & -\sqrt{N_{+}N_{-}}\\[2pt]
-\sqrt{N_{+}N_{-}} & N_{-}
\end{pmatrix}.
\label{eq:rank1}
\end{equation}
The eigenvectors of this matrix are proportional to $(\sqrt{N_{+}},-\sqrt{N_{-}})$ and $(\sqrt{N_{-}},\sqrt{N_{+}})$, which correspond to the $s_{\pm}$ and $s_{++}$ symmetries, respectively. The $s_{++}$ eigenvalue is zero, while the $s_{\pm}$ eigenvalue is
\begin{equation}
\lambda^{0}_{s}=\frac{\mathcal{N}}{2}\,\frac{\Jperp-\Vperp}{2},
\label{eq:MFline}
\end{equation}
where $\mathcal{N}=N_{+}+N_{-}$ is the total density of states at the Fermi level ($\mathcal{N}=1.282/t$ at $\dop=0.5$). Thus, at the mean-field level the pairing induced by $\Jperp$ has $s_{\pm}$ symmetry, and its coupling decreases linearly with $\Vperp$ and vanishes at $\Vperp=\Jperp$ [gray dashed line in Fig.~\ref{fig:Vperp}(a)]. In other words, an out-of-plane Coulomb repulsion equal to the exchange is enough to destroy superconductivity.

If the contribution $(\Jperp/8-\Vperp/4)$ of the charge-constraint sector is not considered, Eq.~(\ref{eq:MFline}) reduces to $\lambda^{0}_{s}=(\mathcal{N}/2)(\Jperp/4)$, which corresponds to the mean-field pairing interaction $\Jperp/4$ of Ref.~\cite{bejas25}, where only the $z$-bond sector was taken into account. For $\dop=0.5$ and $\Jperp=0.8t$ this gives $\lambda^{0}_{s}=0.128$, while including both sectors Eq.~(\ref{eq:MFline}) gives $\lambda^{0}_{s}=0.256$ at $\Vperp=0$.

Finally, the charge-constraint sector contains an additional contribution, coming from the $\delta R$-$\delta\lambda$ elements of $D^{(0)}_{ab}$, which does not involve $\Jperp$ or $\Vperp$. According to Eq.~(\ref{eq:chip}), $\chi'$ is proportional to the difference between the occupations of the two bands, which is small for the small out-of-plane hopping considered here, so that $\chi'$ is much smaller than $\mu$. Therefore, this contribution is nearly the same for all $\nu$ and $\nu'$ ($\GamT_{\nu\nu'}\simeq\mu/\dop$), and it is repulsive because $\mu<0$. It essentially affects only the $s_{++}$ channel, whose eigenvalue becomes strongly repulsive ($\simeq\mathcal{N}\mu/\dop=-0.96$ at $\dop=0.5$).

\subsection{Beyond mean field: screening of $\Vperp$ and robustness of $s_{\pm}$ superconductivity}
\label{sec:spm}

We now include the fluctuations through $\Pi_{ab}$ [Eq.~(\ref{eq:Dyson})]. At $\dop=0.5$ and $\Vperp=0$, the pairing matrix of the $s$
channel is
\begin{equation}
\lambda_{s}=\begin{pmatrix}
\lambda^{++}_{s} & \lambda^{+-}_{s}\\ \lambda^{+-}_{s} & \lambda^{--}_{s}
\end{pmatrix}
=\begin{pmatrix}
-0.064 & -0.262\\ -0.262 & -0.073
\end{pmatrix}.
\label{eq:example}
\end{equation}
The intra-FS elements ($\lambda^{++}_{s}$ and $\lambda^{--}_{s}$) and the inter-FS element $\lambda^{+-}_{s}$ are repulsive. Since $|\lambda^{+-}_{s}|$ exceeds the intra-FS repulsion, the largest eigenvalue is positive, $\lameff_{s}=0.194$. Its eigenvector, $(0.713,-0.701)$, has components of opposite sign, which corresponds to $s_{\pm}$ superconductivity. Thus, the fluctuations do not change the symmetry found at the mean-field level, and the eigenvector
stays close to the one obtained in Sec.~\ref{sec:MF}, with components of similar magnitude and opposite sign, for all the values of $\Vperp$ and $\dop$ considered here. Except close to the charge
instability, where other pairing channels become leading (see below), $s_{\pm}$ is the leading pairing symmetry, and we discuss it first.

\begin{figure}[!ht]
\centering
\includegraphics[]{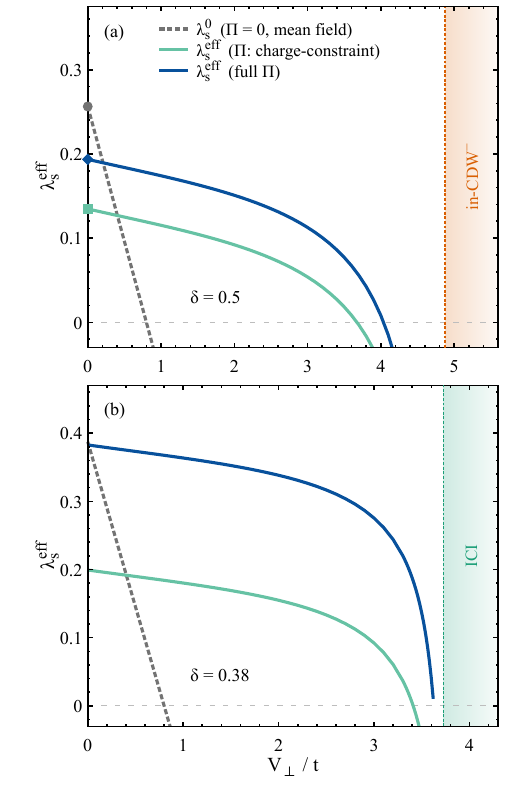}
\caption{Coupling $\lameff_{s}$ for the $s_{\pm}$ symmetry as a function of
$\Vperp$ for $\Jperp=0.8t$ and $T=0$, at (a) $\dop=0.5$ and (b) $\dop=0.38$. The gray dashed line is the
mean-field coupling $\lambda^{0}_{s}$. The green line is the
coupling beyond mean field keeping only the charge-constraint sector of
$\Pi_{ab}$, and the blue line is the full calculation. In (a), the circle, square, and diamond mark the values at $\Vperp=0$ discussed in the text. The shaded region marks the instability of the CHP state, in which the charge modulation has opposite sign on the two planes. In (a) it is an incommensurate out-of-phase
charge-density wave (in-CDW$^{-}$) with $\qc=(\pi,0.45\pi)$ at
$\Vperp^{c}\simeq4.9t$. In (b) it is an interlayer charge imbalance (ICI),
which occurs at $\qc=(0,0)$, at $\Vperp^{c}\simeq3.7t$.}
\label{fig:Vperp}
\end{figure}

Figure~\ref{fig:Vperp}(a) shows the
coupling $\lameff_{s}$ as a function of the out-of-plane Coulomb repulsion
$\Vperp$ at quarter-filling, $\dop=0.5$. Three levels of calculation are compared. The gray dashed
line is the mean-field coupling, computed numerically with $D^{(0)}_{ab}$, which is well reproduced by Eq.~(\ref{eq:MFline}). The blue line is the coupling beyond mean field, where the
bosonic propagator is dressed by the full $6\times6$ self-energy $\Pi_{ab}$, and the green
line is an intermediate calculation in which only the charge-constraint
sector of $\Pi_{ab}$ ($a,b=1,\dots,4$) is kept.

We start with $\Vperp=0$. At the
mean-field level both sectors of Eq.~(\ref{eq:D0}) contribute equally, and the coupling is $\lambda^{0}_{s}=0.256$ [circle in Fig.~\ref{fig:Vperp}(a)], twice the value $0.128$ of the $z$-bond sector alone (Sec.~\ref{sec:MF}). The fluctuations change this picture
in two ways. The charge-constraint fluctuations screen the influence of $\Jperp$ in the charge-constraint sector almost completely. Keeping only that sector in $\Pi_{ab}$ [square in Fig.~\ref{fig:Vperp}(a)], the coupling drops to about half of the mean-field value, i.e., close to the value $0.128$ of the $z$-bond sector alone. The $z$-bond
fluctuations, instead, enhance the pairing, and take the coupling from the
square to the full result $\lameff_{s}=0.194$ obtained above [diamond in Fig.~\ref{fig:Vperp}(a)], which is about $50\%$ larger than the mean-field value of the $z$-bond sector. This enhancement is due to the proximity to the out-of-plane bond-order phase ($\zBOP$) instability of Refs.~\cite{bejas25,zinni26}, which leads to an interlayer loop-current state~\cite{zinni26}. For $\Jperp=0.8t$ the $\zBOP$ quantum critical point (QCP) is located at $\dop_c\simeq0.35$, and its fluctuations are still sizable at $\dop=0.5$.

The important point is what happens when $\Vperp$ is switched on. The
mean-field coupling is fragile and dies at $\Vperp=\Jperp$
(Sec.~\ref{sec:MF}). The coupling beyond mean field, in contrast, is robust. It decreases slowly and
remains attractive up to $\Vperp\simeq4t$, that is, $\Vperp\simeq5\Jperp$.
The green line in Fig.~\ref{fig:Vperp}(a) shows where this robustness comes from. With the
charge-constraint sector of $\Pi_{ab}$ alone the coupling is already almost
flat, and the $z$-bond sector only shifts it upwards without changing this
behavior. In short, the charge-constraint fluctuations screen the Coulomb
repulsion and the $z$-bond fluctuations reinforce the pairing, and the two act
almost independently, as expected from the dual structure of the charge-constraint and $z$-bond sectors~\cite{zinni26}. This is possible because $\Vperp$ enters only in the
charge-constraint sector [Eq.~(\ref{eq:D0})], which is the one screened by the
constraint fluctuations, whereas the attraction that survives comes mainly
from the $z$-bond sector, where $\Vperp$ does not enter. This also supports the gap equations of Refs.~\cite{bejas25,zinni26}, where the pairing interaction $\Jperp/4$ of the $z$-bond sector was used and $\Vperp$ was not included. The faster decrease seen
for $\Vperp\gtrsim3t$ is not a direct pair-breaking effect of $\Vperp$. It is due to the proximity to the incommensurate out-of-phase
charge-density-wave (in-CDW$^{-}$) instability of the CHP state, which at this doping occurs at
$\Vperp^{c}\simeq4.9t$ with $\qc=(\pi,0.45\pi)$ [shaded region in Fig.~\ref{fig:Vperp}(a)]. Without that
instability the line would remain almost flat. The whole attractive range for $s_{\pm}$ superconductivity
lies inside the stable region.

For completeness, in Fig.~\ref{fig:Vperp}(b) we present results for $\dop=0.38$. The results are qualitatively similar to those in Fig.~\ref{fig:Vperp}(a), with two main differences.
(i) Since $\dop=0.38$ is closer to the $\zBOP$ QCP, the influence of the $\zBOP$ fluctuations (the $z$-bond sector) is larger. (ii) The charge instability (shaded region), which takes place at $\Vperp^{c}\simeq3.7t$, is an interlayer charge imbalance (ICI) with $\qc=(0,0)$.

\begin{figure}[!ht]
\centering
\includegraphics[]{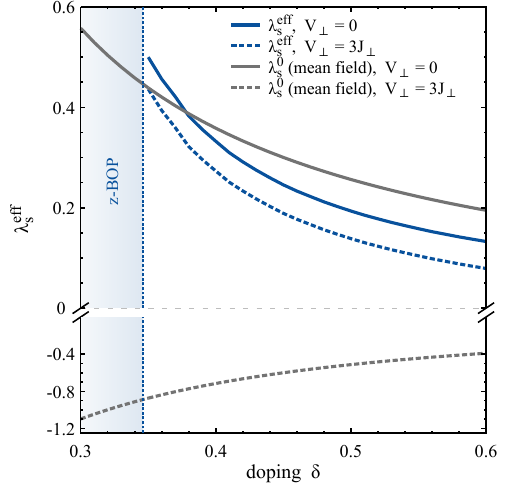}
\caption{Coupling $\lameff_{s}$
for the $s_\pm$ symmetry
as a function of doping $\dop$ for $\Jperp=0.8t$ and $T=0$,
for $\Vperp=0$ (solid) and $\Vperp=3\Jperp=2.4t$ (dashed). The blue lines are the results beyond mean
field and the gray ones the mean-field results. The vertical axis is broken at zero, and the negative part is shown on a compressed scale. The shaded region marks the dopings below the $\zBOP$ QCP at
$\dop_{c}\simeq0.35$, where the CHP state is unstable toward the
$\zBOP$. The mean-field lines, which have no $\Pi_{ab}$, do not see
the instability and are continued inside that region.}
\label{fig:delta}
\end{figure}

Figure~\ref{fig:delta} compares results for $\Vperp=0$ (solid lines) and
$\Vperp=3\Jperp=2.4t$ (dashed lines), well beyond the value where the
mean-field coupling vanishes, as a function of doping. Gray and blue lines are the couplings at the mean-field level and beyond mean field, respectively. The latter at $\Vperp=3\Jperp$ closely follows the one at $\Vperp=0$ over the whole doping range, while the mean-field one is strongly negative at every
doping. Thus, the screening by the constraint works wherever the CHP state
is stable. On lowering the doping the system becomes
unstable toward the $\zBOP$ at
$\dop_{c}\simeq0.35$. Note that beyond mean field the coupling grows on
approaching $\dop_{c}$ for both values of $\Vperp$. The mean-field coupling at $\Vperp=0$ (gray solid line) follows the same trend and increases on lowering the doping, but it does not see the $\zBOP$ instability and evolves smoothly across $\dop_{c}$.

So far we have considered $\Jpar=0$. In the Appendix we show that, for $\Jpar=0.2t$, the mean-field coupling still vanishes at $\Vperp=\Jperp$, while beyond mean field the $s_{\pm}$ coupling remains attractive up to $\Vperp\simeq4.7\Jperp$. Moreover, $s_{\pm}$ remains the leading symmetry at all dopings for both $\Vperp=0$ and $\Vperp=3\Jperp$. Thus, the screening of $\Vperp$ is not a consequence of setting $\Jpar=0$.

We note that the results shown here are qualitatively similar to those obtained for the single-layer $t$-$J$-$V$ model~\cite{zinni21}, where the nearest-neighbor Coulomb repulsion $V$ was shown to be strongly screened by electronic correlations, thereby preserving $d$-wave superconductivity against $V$. The effect of $V$ on $d$-wave superconductivity has also been studied in the two-dimensional Hubbard model~\cite{senechal13,esirgen99,husemann12,jiang18}. In Ref.~\cite{senechal13} it was shown that the pairing is almost unaffected by $V$ if the strong-coupling limit is properly treated.

\begin{figure}[!ht]
\centering
\includegraphics[]{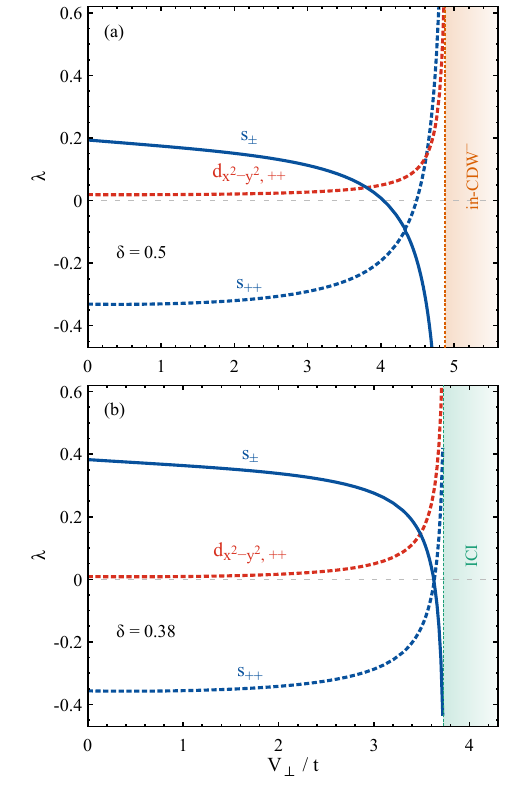}
\caption{Couplings in the $s$ and $d_{x^2-y^2}$ channels as a function of
$\Vperp$ for $\Jperp=0.8t$ and $T=0$, at (a) $\dop=0.5$ and (b) $\dop=0.38$. For each gap symmetry,
the matrix $\lambda^{\nu\nu'}$ has two eigenvalues, one with opposite signs of
the gap on the two FS sheets ($\pm$, solid lines) and one with the same sign
($++$, dashed lines). The blue lines are the $s$ channel and the red line is the $d_{x^2-y^2}$
channel with the same sign on the two FS sheets. The eigenvalue with opposite
sign is negligible or repulsive and is not shown. A positive $\lambda$ is
attractive. The shaded region marks the instability of the CHP state,
as in Fig.~\ref{fig:Vperp}.}
\label{fig:Vperp_sd}
\end{figure}

As mentioned above, the $s_{\pm}$ pairing is attractive inside the stable region. However, something interesting occurs very close to the charge instability, where other pairing channels become attractive. Figure~\ref{fig:Vperp_sd} shows, together with the $s_{\pm}$ coupling, the couplings for the $s_{++}$ state and for the $d_{x^2-y^2}$ channel with the same sign of the gap on the two FS sheets. For $\dop=0.5$ [Fig.~\ref{fig:Vperp_sd}(a)], $s_{\pm}$ is the leading channel up to $\Vperp\simeq3.8t$. Beyond this value the $d_{x^2-y^2}$ channel leads in a narrow window, and for $\Vperp\gtrsim4.6t$ the $s_{++}$ channel takes over. For $\dop=0.38$ [Fig.~\ref{fig:Vperp_sd}(b)], $s_{\pm}$ leads up to $\Vperp\simeq3.5t$ and the $d_{x^2-y^2}$ channel leads from there up to the instability. That is, there is a crossover from $s_{\pm}$ to $s_{++}$ or $d_{x^2-y^2}$ pairing very close to the charge instability, and the leading symmetry depends on whether the instability is in-CDW$^{-}$ or ICI.

These pairings have a different nature. While $s_{\pm}$ is triggered by $\Jperp$, which acts mainly as an unretarded interaction, the $s_{++}$ and $d_{x^2-y^2}$ pairings are mediated by charge fluctuations. Near the charge instability their couplings grow and diverge on approaching $\Vperp^{c}$. Although these pairings are genuine results of the model, we find them unlikely, because they occur only close to $\Vperp^{c}$, which means that a real system would have to be located in a narrow region near that instability. In contrast, $s_{\pm}$ superconductivity exists in a broader range of $\Vperp$.

We find this crossover close to the charge instability qualitatively similar to that discussed in Refs.~\cite{zhan2025i,xi2025,braz2025}, where the inclusion of the out-of-plane Coulomb repulsion suppresses the $s_{\pm}$ pairing triggered by spin-density fluctuations and promotes $d$-wave superconductivity, as the system enters a charge-fluctuation regime. However, the change of symmetry found here is abrupt and occurs close to the charge instability, whereas the weak-coupling approach yields a smoother transition [see Fig.~6(b) in Ref.~\cite{xi2025}]. We attribute this difference to the fact that strong correlations in the present approach effectively suppress the role of $\Vperp$ in the pairing channel. Despite this similarity, we stress that the main message of this work is not this crossover between different pairing states but the screening of $\Vperp$ by correlations, which makes $s_{\pm}$ superconductivity robust over a broad range.

\section{Conclusions}
\label{sec:conclusions}

We have studied the role of the out-of-plane Coulomb repulsion $\Vperp$ in the bilayer $t$-$\Jperp$-$\Vperp$ model, using a large-$N$ approach that includes fluctuations beyond mean field. In this model, $s_{\pm}$ superconductivity is induced by the out-of-plane spin exchange $\Jperp$. At the mean-field level, superconductivity is very fragile, since it is destroyed by an out-of-plane
Coulomb repulsion as small as $\Vperp=\Jperp$. However, the essential ingredient of the $t$-$\Jperp$-$\Vperp$ model is the no-double-occupancy constraint, which is not well captured at the mean-field level. Thus, the robustness of the pairing against $\Vperp$ is missed by such a treatment. Beyond mean field, the
fluctuations of this constraint screen $\Vperp$, and superconductivity survives up to $\Vperp\simeq5\Jperp$ at quarter-filling. The screening operates at every doping at which the CHP state is stable. Other pairing symmetries, $s_{++}$ and $d_{x^2-y^2}$, become leading only close to the charge instability, where the pairing is mediated by charge fluctuations.

Although our results were derived within a minimal $t$-$\Jperp$-$\Vperp$ model, we expect their implications to extend to multiorbital descriptions of bilayer nickelates. If these materials are strongly correlated, the no-double-occupancy constraint, or its generalization to several orbitals, must also be imposed in such descriptions, and its fluctuations should lead to physics qualitatively similar to that discussed here. In particular, the self-energy of the charge-constraint sector, which in our calculation is responsible for the screening of $\Vperp$ in the pairing channel, would also be present in those descriptions once strong correlations are included. In this sense, the present minimal model provides a conceptual basis for the physics of strongly correlated multiorbital models. Our findings thus support multiorbital calculations in which $\Vperp$ is neglected, including those performed at the weak-coupling level, since correlations would strongly reduce the effect of $\Vperp$ on $s_\pm$ superconductivity.

\begin{acknowledgments}
The authors thank F.~G\'omez, M.~Hepting, and A.~Suthar for fruitful discussions, and P.~Bonetti for a critical reading of the manuscript.
Parts of the results
presented in this work were obtained by using the facilities of
the CCT-Rosario Computational Center, member of the High
Performance Computing National System (SNCAD, MincyT-Argentina). A.~Greco acknowledges the Max Planck Institute for Solid State Research in Stuttgart for hospitality and financial support.
\end{acknowledgments}

\appendix*
\section{Role of the in-plane exchange $\Jpar$}
\label{app:Jpar}

\begin{figure}[t]
\centering
\includegraphics[]{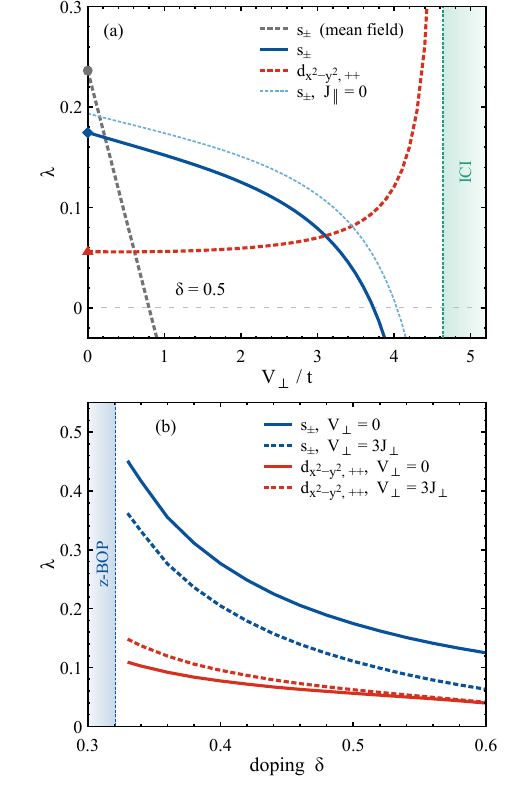}
\caption{Couplings for $\Jpar=0.2t$, $\Jperp=0.8t$, and $T=0$. (a) Couplings as a function of $\Vperp$ at $\dop=0.5$. The gray dashed line is the mean-field coupling for the $s_{\pm}$ symmetry. The blue solid line is the coupling beyond mean field for the $s_{\pm}$ symmetry, and the red dashed line is the one for the $d_{x^2-y^2}$ channel with the same sign of the gap on the two FS sheets ($++$). The thin dashed line is the $s_{\pm}$ coupling beyond mean field for $\Jpar=0$ [Fig.~\ref{fig:Vperp}(a)]. The circle, diamond, and triangle mark the values at $\Vperp=0$ discussed in the text. The shaded region marks the ICI instability of the CHP state at $\Vperp^{c}\simeq4.6t$. (b) Couplings beyond mean field as a function of doping for $\Vperp=0$ (solid) and $\Vperp=3\Jperp=2.4t$ (dashed). The blue lines are the $s_{\pm}$ symmetry and the red ones the $d_{x^2-y^2}$ channel with the same sign on the two FS sheets. The shaded region marks the dopings below the $\zBOP$ QCP at $\dop_{c}\simeq0.32$.}
\label{fig:Jpar}
\end{figure}

The results of the main text were obtained with $\Jpar=0$. Here we include the in-plane exchange $\Jpar$ between nearest neighbors within each plane~\cite{bejas25} and repeat the calculations of Sec.~\ref{sec:main}. We take $\Jpar=0.2t$, which is an upper bound for bilayer nickelates~\cite{zinni26}, and keep all the other parameters unchanged.

The in-plane exchange modifies the pairing problem in three ways. First, it generates an in-plane bond field with static value $\chi$, which renormalizes the nearest-neighbor hopping in $\varepsilon^{\parallel}_{\kvec}$ from $t\dop/2$ to $t\dop/2+\chi$. Second, the fluctuations of this field along $x$ and $y$ add eight components to the bosonic field of Eq.~(\ref{eq:dX}), so that $D_{ab}$ becomes a $14\times14$ matrix. Third, the vertices of the new components depend on momentum, in contrast to the constant vertices of Eq.~(\ref{eq:vertices}). As a consequence, $\Jpar$ provides a direct attraction in the $d_{x^2-y^2}$ channel, as in the single-layer $t$-$J$ model~\cite{zinni21}.

At the mean-field level the new contributions act within each plane and are the same in the two planes. After the rotation of Eq.~(\ref{eq:U}) they enter equally in all the elements of $\GamT_{\nu\nu'}$, and therefore they modify the $s_{++}$ eigenvalue and leave the $s_{\pm}$ one essentially unchanged. Equation~(\ref{eq:MFline}) keeps its form, and $\Jpar$ enters only through the density of states, which changes from $\mathcal{N}=1.282/t$ to $\mathcal{N}=1.181/t$ at $\dop=0.5$. The mean-field $s_{\pm}$ coupling is $\lambda^{0}_{s}=0.236$ at $\Vperp=0$ [circle in Fig.~\ref{fig:Jpar}(a)] and still vanishes at $\Vperp=\Jperp$ [gray dashed line in Fig.~\ref{fig:Jpar}(a)].

Figure~\ref{fig:Jpar}(a) shows the couplings beyond mean field at $\dop=0.5$. The $s_{\pm}$ coupling is $\lameff_{s}=0.175$ at $\Vperp=0$ [diamond in Fig.~\ref{fig:Jpar}(a)], to be compared with $0.194$ for $\Jpar=0$, and it remains attractive up to $\Vperp\simeq3.7t$, that is, $\Vperp\simeq4.7\Jperp$. The curve follows the one for $\Jpar=0$ with a moderate reduction, which shows that the fluctuations of the in-plane bond fields do not weaken the screening of $\Vperp$. The $d_{x^2-y^2}$ coupling is $0.056$ at $\Vperp=0$ [triangle in Fig.~\ref{fig:Jpar}(a)] and is nearly independent of $\Vperp$ far from the charge instability. It exceeds the $s_{\pm}$ one only for $\Vperp\gtrsim3.1t$, while for $\Jpar=0$ this occurs at $\Vperp\simeq3.8t$. As in the main text, this crossing is due to the proximity to the charge instability, where the charge fluctuations suppress the $s_{\pm}$ coupling and enhance the $d_{x^2-y^2}$ one. Therefore, $s_{\pm}$ remains the leading symmetry except close to the charge instability, as for $\Jpar=0$. The charge instability occurs at $\Vperp^{c}\simeq4.6t$ and is an ICI with $\qc=(0,0)$, instead of the in-CDW$^{-}$ found at $\Vperp^{c}\simeq4.9t$ for $\Jpar=0$.

Figure~\ref{fig:Jpar}(b) shows the doping dependence for $\Vperp=0$ and $\Vperp=3\Jperp$. With $\Jpar=0.2t$ the $\zBOP$ QCP moves from $\dop_{c}\simeq0.35$ to $\dop_{c}\simeq0.32$, in agreement with Ref.~\cite{zinni26}. Both couplings grow on lowering the doping, but the $s_{\pm}$ one grows faster, and it stays above the $d_{x^2-y^2}$ one over the whole doping range for both values of $\Vperp$.

Therefore, even for the upper bound $\Jpar=0.2t$ the picture of the main text does not change. The mean-field $s_{\pm}$ pairing is destroyed at $\Vperp=\Jperp$, the constraint fluctuations screen $\Vperp$, and $s_{\pm}$ superconductivity remains the leading instability over a broad range of $\Vperp$ and doping. The effect of $\Jpar$ is only quantitative, since it reduces the range where $s_{\pm}$ leads from $\Vperp\simeq3.8t$ to $\Vperp\simeq3.1t$. This supports our focus on the out-of-plane exchange $\Jperp$.

\bibliography{main_clean}

\end{document}